\documentclass[a4paper,11pt]{article}
\usepackage{pos}
\usepackage{lineno}
\usepackage[T1]{fontenc}
\usepackage[utf8]{inputenc}
\usepackage{lmodern}
\usepackage{microtype}
\usepackage{amsmath}
\usepackage{hyperref} 
\usepackage[capitalize]{cleveref}

\graphicspath{{figures/}}

\title{The OCTOPUS Project for Lepton-Collider Vertex-Detector R\&D}
\ShortTitle{The OCTOPUS Project for Lepton-Collider Vertex-Detector R\&D}

\author*[a]{Dominik Dannheim}
\author[b]{Franck Agnese}
\author[b]{Jeremy Andrea}
\author[c]{Malte Backhaus}
\author[d]{Marlon Barbero}
\author[b]{Jérôme Baudot}
\author[e]{Thomas Bergauer}
\author[b]{Gregory Bertolone}
\author[b]{Auguste Besson}
\author[f]{Marco Bomben}
\author[g]{Daniela Bortoletto}
\author[d]{Patrick Breugnon}
\author[h]{Florencia Canelli}
\author[b]{Gilles Claus}
\author[b]{Olivier Clausse}
\author[h]{Leena Diehl}
\author[h]{Jona Dilg}
\author[i]{Jochen Dingfelder}
\author[b]{Andrei Dorokhov}
\author[b]{Ziad El Bitar}
\author[b]{Xiaochao Fang}
\author[j,i]{Ono Feyens}
\author[d]{Denis Fougeron}
\author[b]{Camille Fournier}
\author[c]{Matthew Lewis Franks}
\author[b]{Mathieu Goffe}
\author[j,i]{Ingrid Maria Gregor}
\author[b]{Fadoua Guezzi Messaoud}
\author[j,k]{Nellie Gustafsson}
\author[e]{Juraj Habala}
\author[c]{Theresa Heinz}
\author[j]{Lennart Huth}
\author[h,l]{Armin Ilg}
\author[e]{Christian Irmler}
\author[b]{Kimmo Jaaskelainen}
\author[m]{Zdenko Janoška}
\author[h]{Ben Kilminster}
\author[j]{Finn King}
\author[i]{Tetsuichi Kishishita}
\author[i]{Hans Krüger}
\author[m]{Monika Kuncová}
\author[m]{Lukáš Kvasnička}
\author[j,i]{Stephan Lachnit}
\author[h]{Anna Macchiolo}
\author[e]{Lev Maleev}
\author[j,i]{Larissa Mendes}
\author[d]{Mohsine Menouni}
\author[b]{Frédéric Morel}
\author[m]{Radek Novotný}
\author[a]{Younes Otarid}
\author[d]{Patrick Pangaud}
\author[b]{Jean-Sébastien Pelé}
\author[b]{Willy Perrin}
\author[j]{Christian Reckleben}
\author[j,n]{Sara Ruiz Daza}
\author[e]{Roberto Russo}
\author[b]{Elio Sacchetti}
\author[h]{Daria Senina}
\author[b]{Serhy Senyukov}
\author[j]{Simon Spannagel}
\author[b]{Matthieu Specht}
\author[m]{Peter Švihra}
\author[b]{Isabelle Valin}
\author[o]{Remy van Putten}
\author[j]{Tomas Vanat}
\author[j]{Anastasiia Velyka}
\author[j]{Gianpiero Vignola}
\author[b]{Christophe Wabnitz}
\author[c]{Rainer Steffen Wallny}
\author[i]{Alexander Walsemann}
\author[g]{Xiyang Wang}
\author[b]{Liana Wassouf}
\author[o]{Håkan Wennlöf}
\author[d]{Danwei Xu}

\affiliation[a]{CERN, Geneva, Switzerland}
\affiliation[b]{Université de Strasbourg, CNRS, Strasbourg, France}
\affiliation[c]{ETH Zurich, Switzerland}
\affiliation[d]{Aix Marseille Univ, CNRS/IN2P3, CPPM, Marseille, France}
\affiliation[e]{Marietta Blau Institute for Particle Physics of the Austrian Academy of Sciences, Vienna, Austria}
\affiliation[f]{APC, Université Paris Cite, CNRS/IN2P3, Paris, France}
\affiliation[g]{Department of Physics, Oxford University, Oxford, United Kingdom}
\affiliation[h]{University of Zurich, Switzerrland}
\affiliation[i]{University of Bonn, Germany}
\affiliation[j]{Deutsches Elektronen-Synchrotron DESY, Hamburg, Germany}
\affiliation[k]{Lund University, Sweden}
\affiliation[l]{Now at Université de Strasbourg, CNRS, Strasbourg, France}
\affiliation[m]{Faculty of Nuclear Sciences and Physical Engineering, CTU, Prague, Czechia}
\affiliation[n]{Now at University of Bern, Switzerland}
\affiliation[o]{Nikhef, Amsterdam, The Netherlands}

\emailAdd{dominik.dannheim@cern.ch}

\renewcommand{\printHeadAuthors}{D. Dannheim et al.}

\begin{document}

\abstract{ 
\textbf{Abstract:}
The OCTOPUS project focuses on the simulation, development, and evaluation of fine-pitch monolithic pixel sensors produced in the TPSCo 65 nm CMOS imaging process. All activities are pursued within the DRD3 collaboration on solid-state detectors. The key final development goals target the requirements of vertex detectors for future lepton-collider experiments. They include a single-point resolution of 3 µm, a time resolution below 10 ns, a pixel hit-rate capability of up to 100 MHz/cm$^2$, thinning to $\lesssim$50~µm, an average power consumption below 50 mW/cm$^2$, a minimal inactive periphery area, and a sensor architecture scalable to a large-area detector system and withstanding up to 10$^{14}$n$_{eq}$/cm$^2$ of non-ionizing radiation exposure. The development of new high-resolution sensors for beam telescopes is foreseen as an intermediate target, with relaxed power-consumption, rate and radiation-hardness requirements. This contribution introduces the project and presents the current status and plans in the areas of simulations, ASIC design and technology-demonstrator evaluation.
}

\FullConference{%
 34th International Workshop on Vertex Detectors (VERTEX 2026)\\
  20–24 July 2026\\
  Stoos Lodge, Stoos, Switzerland
}


\maketitle

\section{Introduction}
Precision flavour tagging and lifetime measurements at future e$^\text{\texttt{+}}$e$^-$ colliders, such as the proposed FCC-ee~\cite{FCCee-feasibility}, call for multi-layer silicon-pixel vertex detectors that combine excellent position and timing resolution with ultra-low material and power budgets and robustness against high rates of beam-induced backgrounds. The required single-plane spatial resolution near $3\,\upmu\mathrm{m}$ and material budget below 0.25\%~X$_0$ per layer imply the use of thin ($\lesssim$50~µm) sensors with fine pitch ($\approx$20~µm) and low-power electronics ($\lesssim$50~mW/cm$^2$) compatible with air cooling. The sensor and circuit design need to cope with expected beam-induced background pixel hit rates of up to 100~MHz/cm$^2$ in the innermost regions and non-ionizing radiation exposure up to 10$^{14}$n$_{eq}$/cm$^2$. A total ionizing dose (TID) of up to  100~kGy is expected. Depending on the collider configuration, time tagging of hits with below 10 nanosecond precision could be required, to suppress out-of-time hits from beam backgrounds and back-scattered particles. A scalable circuit architecture with minimal dead area is mandatory to enable 3-side buttable module integration, as needed for seamless tiling to large detector systems with hermetic coverage.

The OCTOPUS (``Optimized CMOS Technology fOr Precision in Ultra-thin
Silicon'') project \cite{octopus-website,octopus-proposal}, performed within the ECFA DRD3 collaboration on semiconductor detector R\&D \cite{drd3-website},
develops monolithic active pixel sensors targeting the requirements described above. 
The project scope includes simulation-based sensor optimization, circuit design and experimental characterization. Close collaboration with the MANTA DRD3 project for the outer tracking layers of future collider detectors \cite{MANTA-DRD3-project} enables common front-end and readout developments. A staged approach is pursued for OCTOPUS, which includes a sensor for beam telescopes (OCTOPUS-1) as an intermediate target, for which the power-consumption, hit-rate and radiation-hardness requirements each are about one order of magnitude less stringent than for the final e$^\text{\texttt{+}}$e$^-$-collider use case described above. 

The OCTOPUS developments are based on the TPSCo 65 nm CMOS imaging process with custom process modifications and a small-collection-electrode design. The process has previously been qualified for high-energy physics applications and shown promising performance in large-scale prototyping and measurement campaigns \cite{Ripamonti:2025tps,king2026}. However, these performance achievements correspond to different devices and operating conditions and include small-scale analogue test devices with external readout. They therefore do not establish simultaneous fulfilment of all OCTOPUS requirements by one integrated sensor, but rather serve as the starting point for the  sensor- and circuit-design studies described in the following.
\section{Sensor simulations}
Accurate and efficient sensor simulations are required for the optimization and performance evaluation of different sensor-design choices, both on single sensor level and for full detector systems. 
\subsection{Simulation-based sensor optimization}
The OCTOPUS circuit concept constrains the pixel pitch to a minimum value of approximately 20$\times$20~µm$^2$. A sufficient amount of charge sharing between neighbouring pixels is therefore required, to reach the targeted position resolution of 3~µm through charge interpolation in multi-pixel clusters. At the same time, full efficiency and uniform sensor timing at the few nanosecond level need to be achieved.
A careful optimisation of the field-shaping sensor structures is therefore performed, based on a combination of detailed TCAD finite element electric-field simulations with Allpix-Squared Monte Carlo simulations of particle interactions, charge transport and circuit response \cite{tcad2020,allpix2022,Mendes2025}.

\begin{figure}[tb]
  \centering
  \includegraphics[width=\textwidth]{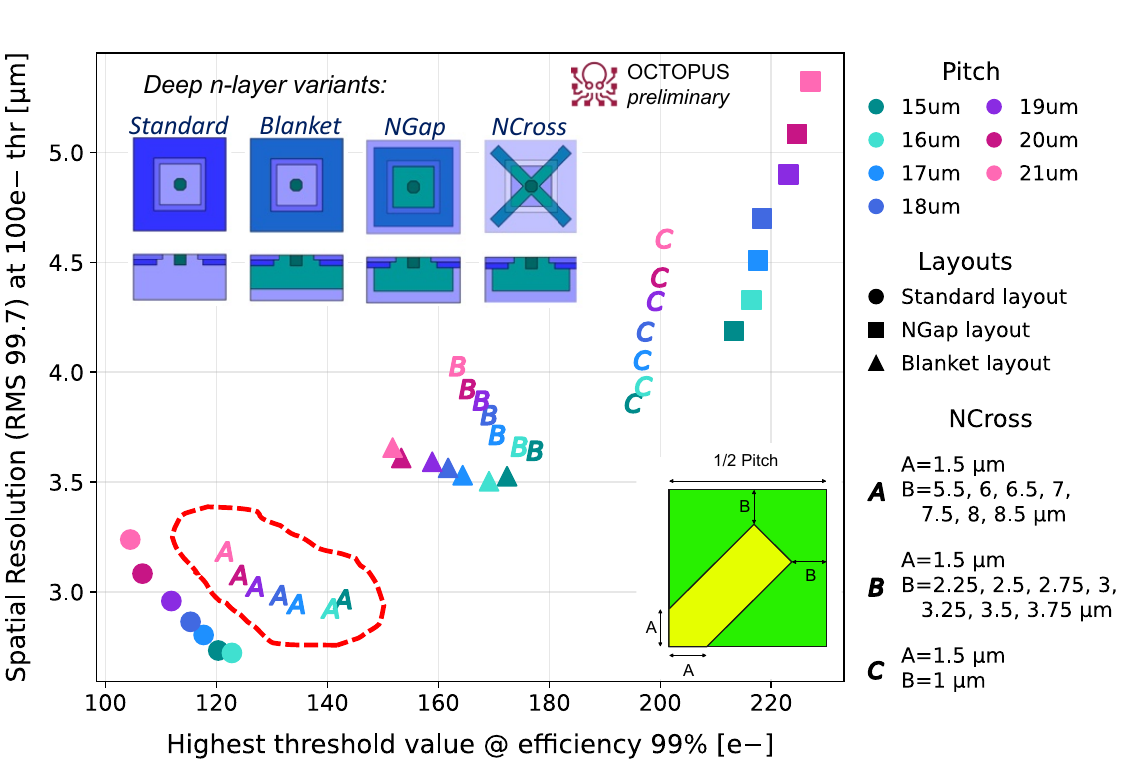}
  \caption{Allpix-Squared simulated spatial resolution as a function of the detection threshold for 99\% efficiency, obtained with analog charge readout, assuming a detection threshold of 100~$e^-$, and a single-pixel noise of 10~$e^-$. Various pitches are shown in different colours and different layouts of the field-shaping deep n-layer are shown with different markers, as indicated schematically in top views and cross sections in the inset. The \emph{NCross} variants considered for OCTOPUS are highlighted with a dashed red circle.}
  \label{fig:Ncross-simulations}
\end{figure}

The TPSCo 65 nm CMOS imaging process offers a charge-collecting  epitaxial layer of approximately 10~µm thickness. Full depletion of this epitaxial layer is achieved through a field-shaping deep n-type implant layer under the small collection electrode. Previous designs of the deep n-layer have focused on increasing efficiency and charge-collection uniformity, thereby significantly reducing charge sharing between neighbouring pixels \cite{Snoeys:2023hF}. The OCTOPUS optimisation studies, on the other hand, resulted in a cross-shaped n-layer segmentation (\emph{NCross}), providing a balance between fast and uniform charge collection and sufficient charge sharing. For a pitch around
20~µm, simulations indicate signal peaking near pixel
corners within approximately 3 ns. \cref{fig:Ncross-simulations} shows the spatial-resolution at a threshold of $100\,e^{-}$ as a function of the highest threshold value with a detection efficiency of 99\% for different pixel pitches and n-layer geometries. With analog readout of the pixel charge, the simulated
spatial resolution for the \emph{NCross} designs reaches approximately 3~µm at a
threshold of $100\,e^{-}$, with an efficiency above 99\% up to a threshold of approximately $120\,e^{-}$.
While these results do not include effects from the digitization of the charge signal, it has been verified that the difference in obtained position resolution remains within 0.1~µm in the relevant threshold region, when changing from a fully analog charge signal to a digitisation with only two bins. 

\subsection{Full-detector simulations with charge-collection maps}
Full-detector performance simulations rely on precise modeling of sensor effects. 
The detailed charge-transport calculations shown in the previous section are however too computationally expensive for large-scale simulations with realistic vertex-detector geometries. A new \emph{CCMap}
digitiser using charge-collection maps imported from detailed TCAD + Allpix-Squared simulations has therefore been developed and implemented in the Key4hep~\cite{Key4hepStack2023} full-detector simulation framework. 
Spatial subdivisions of the sensor (\emph{voxels}) are mapped to
charge-sharing matrices containing the response of the adjacent readout electrodes for a given energy-deposition position.  

\begin{figure}[tb]
  \centering
  \includegraphics[width=\textwidth]{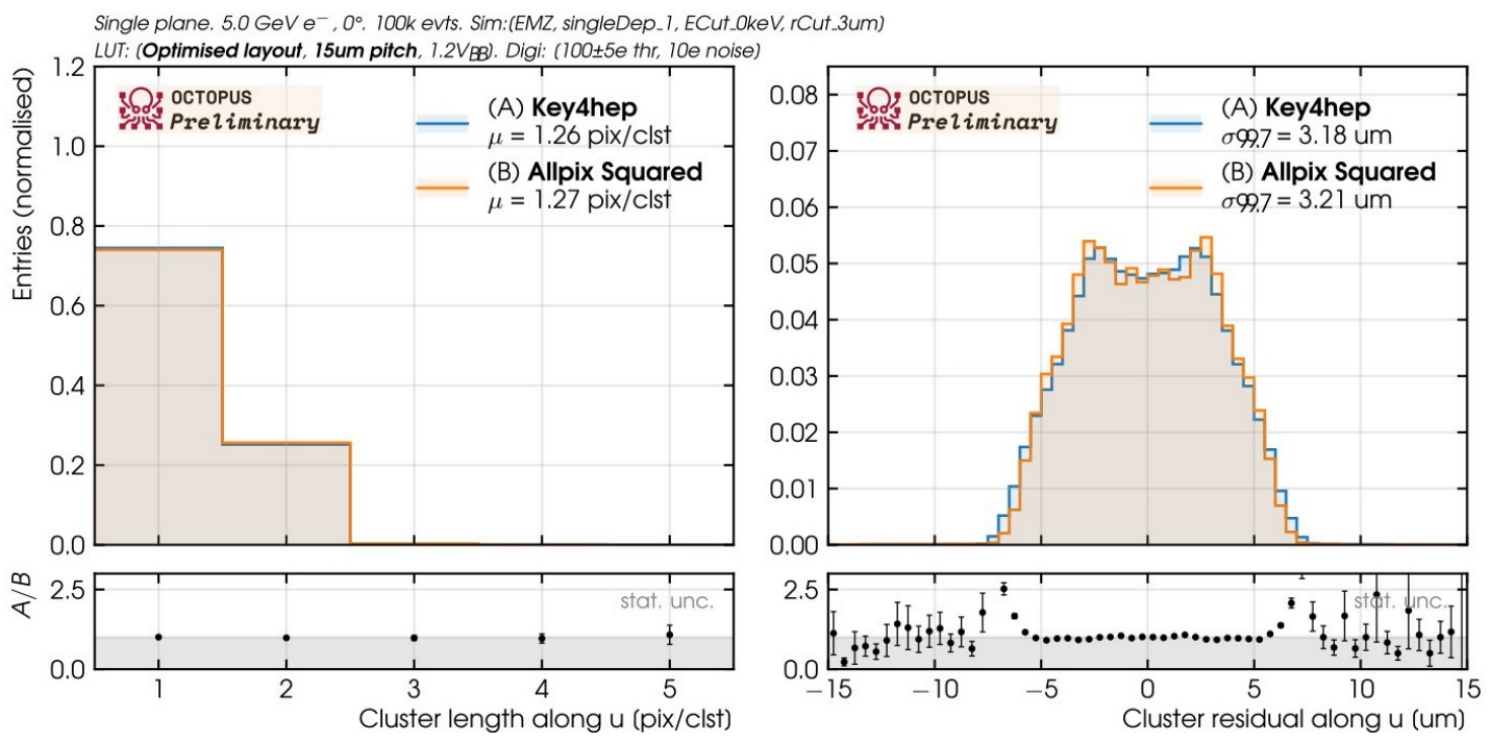}
  \caption{Comparison of cluster length (left) and cluster-position residuals (right)
  from the \emph{CCMap} Key4hep digitiser and using the charge-collection maps directly in the detailed Allpix-Squared simulation.}
  \label{fig:digitiser}
\end{figure}

\cref{fig:digitiser} shows a comparison of detailed Allpix-Squared simulations with the new \emph{CCMap} digitiser in Key4hep, performed for single minimum-ionising particles (MIPS) at perpendicular incidence and using voxels of 0.5$\times$0.5$\times$0.5~µm$^3$. Excellent agreement to better than 1\% is observed between the two simulation approaches for clustering and position-resolution observables. 
The \emph{CCMap} digitiser algorithm reduces the computing time by at least three orders of magnitude, compared to the AllpixSquared simulation based on step-wise charge drift in TCAD-simulated electric fields. This will enable routinely running the detailed simulation of the sensor response in the Key4hep full simulation. 

The \emph{CCMap} digitiser is already used in the simulation of beam-background events for the IDEA \cite{IDEAStudyGroup:2025fcc} and ALLEGRO \cite{Pekkanen:2024nba} detector concepts for FCC-ee. Validation with angled tracks, as well as a physics benchmark study with B$^0$ $\rightarrow$ K$^*\tau\tau$ events are in progress.

\section{Chip design}
\begin{figure}[tb]
 \centering
  \includegraphics[width=\textwidth]{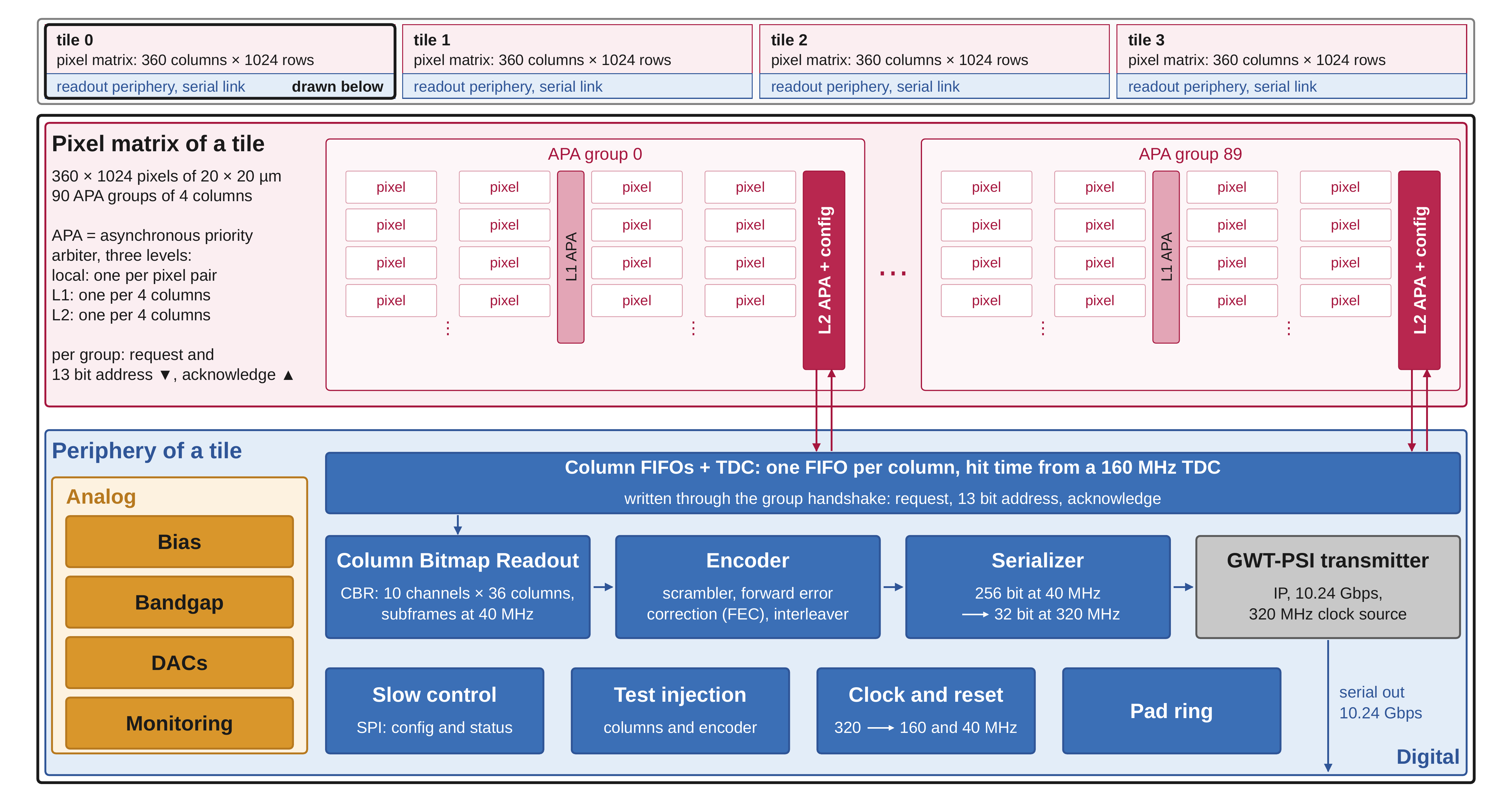}
   \caption{Schematic OCTOPUS floor plan. The first beam-telescope demonstrator OCTOPUS-1 is foreseen to contain the full reticle height, but only one of the four tiles.}
  \label{fig:floorplan}
\end{figure}

\cref{fig:floorplan} shows a schematic of the current floor plan for OCTOPUS. 
The design targets a full-reticle chip with 1,440 columns and 1,024 rows at a pixel pitch near 20$\times$20~µm$^2$, corresponding
to an active matrix of roughly 3$\times$2~cm$^2$. 
The active matrix is divided into 4 tiles of 360 x 1024 pixels that are further sub-divided into 90 groups of 4 columns. 
The first beam-telescope demonstrator OCTOPUS-1, which is currently under design, is foreseen to contain the full-reticle height, but only one of the four tiles.
The clock-less matrix readout is based on a power-efficient 
Asynchronous Priority Arbiter (APA) scheme, which preserves nanosecond-level timing of hits at high rates.
The bottom-only periphery provides analog power and biasing circuits,  hit time stamping with a Time-to-Digital (TDC) converter, as well as data merging and off-chip interfacing.

Slow control over SPI, test injection, clock and reset, and the pad ring complete the digital periphery; bias, bandgap, DACs and monitoring form the analog part.

Triple Modular Redundancy (TMR) is foreseen for all critical components, to ensure robustness against Single Event Effects (SEE) from ionising radiation.

\subsection{Pixel front-end and biasing}
The baseline design for the analog pixel front end builds on the compact DPTS amplifier and
discriminator \cite{piro2023}. Its small footprint of 84~µm$^2$ leaves sufficient space for
digital circuitry in the pixel. The available operating
range extends from approximately 12~nW to 5~µW per pixel.

At 120~nW per pixel, the uncorrected time
resolution for MIPs is approximately 30~ns, dominated by time walk.
For a 20$\times$20~µm$^2$ pixel, this operating point
corresponds to approximately 30~mW/cm$^2$ of analog power.
Time-over-threshold (ToT) charge measurement is required for offline time-walk correction,
resulting in a corrected timing resolution of approximately 6~ns at the same
front-end power. The ToT measurement also enables charge interpolation to improve spatial resolution, as well as dE/dx measurements for particle identification in a multi-layer detector configuration.
A Schmitt trigger hysteresis circuit is foreseen for each pixel, to prevent spurious signals from the discriminator output from corrupting the Time-of-Arrival (ToA) and ToT time-stamping performed in the periphery. 

The chosen powering and biasing concept uses bottom-fed independent local biasing regions to compensate the expected voltage drop of up to 5~mV along the columns. Replicated horizontal analog biasing units extend this arrangement across the matrix.
Current design efforts focus on optimising the shielding, to limit coupling from digital lines into the analog domain.

\subsection{Asynchronous Priority Arbiter matrix architecture}
\begin{figure}[tb]
  \centering
  \includegraphics[width=\textwidth]{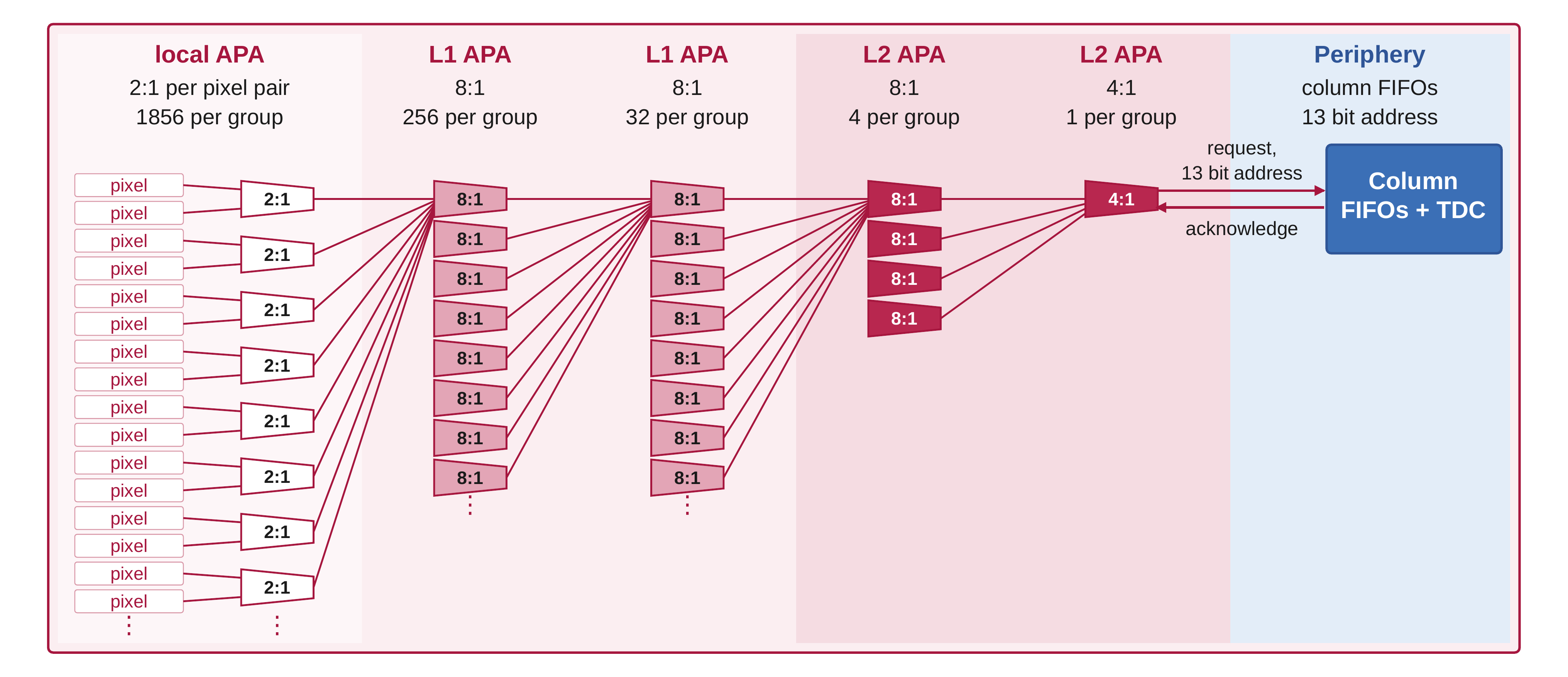}
  \caption{Schematic representation of APA readout tree considered for OCTOPUS-1.}
  \label{fig:apa}
\end{figure}

A fully asynchronous fixed-priority arbiter (APA) scheme \cite{Eguenounon2021, Soudier2024} transports self-triggered hit information to the periphery without a matrix clock, as shown schematically in \cref{fig:apa}. 

Both rising and falling discriminator edges reach the
peripheral time-stamping circuitry through the three-level APA tree, supporting time-of-arrival and time-over-threshold measurements. A local arbiter serves a pair of pixels.
A level 1 arbiter in the middle of each group  merges the data to 32 parallel paths, which are merged to a single output by the level 2 APA located at the edge of each group. The output data is passed to the periphery with a request, a 13 bit address that includes the edge bit, and an acknowledge.

a level 1 arbiter between two pairs serves four columns, and one vertical level 2 arbiter in the middle of each group of four columns passes the edge signal to the periphery with a request, a 13 bit address that includes the edge bit, and an acknowledge.

The pixel dead time is driven by the requirement to unambiguously measure the rising and falling edges for each hit. 
A dead time of O(1-10) µs per pixel is expected for OCTOPUS, depending on the front-end tuning for the signal fall time. At 100 MHz/cm$^2$, the readout chain is simulated to lose 0.003\% of the hit edges in the 8-deep column buffers. 

The systematic variations of the readout latency introduced by the APA tree were simulated to be at the level of a few nanoseconds and can be corrected for offline, resulting in a total contribution of the APA and readout chain of $\lesssim$1~ns.

\subsection{End-of-column readout}
At the end of the columns, asynchronous-write FIFOs connect the matrix
to a clocked readout system (\cref{fig:floorplan}). 

Rising and falling edges are stored with an 11-bit time stamp from a 160 MHz TDC with 6.25~ns binning. 
The column bitmap readout (CBR) collects the FIFO contents of 10 channels of 36 columns into subframes at 40 MHz.

An encoder scrambles the payload, adds a Reed-Solomon forward error correction code and interleaves both into a 256-bit frame; the frame leaves the encoder as 32-bit words at 320~MHz, and a GWT-PSI serializer with a line driver \cite{alice-its3-tdr} sends it out at 10.24 Gbit/s on one differential pair per tile.

The transferred pixel hit data frame consists of a payload of 230 bits -- containing up to 5 hits / 10 edges -- plus 26 bits for header and forward error correction. Four 10.24 Gbit/s links are envisaged for the full matrix at a maximum pixel hit rate of 100~MHz/cm$^2$. 

For the beam-telescope use case, lower maximum pixel hit rates of <10~MHz/cm$^2$ are expected. Therefore also an operation mode with reduced link speed of 5 Gbit/s is foreseen. A round-robin arbitration column-merging scheme is also under study, as an alternative to the CBR. It offers robust operation and high efficiency at lower rates, enabling readout of a full-size chip with only one 10.24 Gbit/s link.

\section{Demonstrator testing and future submissions}

The asynchronous APA readout concept is currently under test with the SPARC technology demonstrator \cite{Soudier2024}, a 1.5$\times$1.5~mm$^2$  chiplet containing a 28$\times$32 pixel matrix with four different arbiter-tree configurations and an average pixel size of 24.1$\times$16~µm$^2$. Peripheral 250 MHz timestamps provide time-of-arrival and time-over-threshold information. 
Initial Caribou-DAQ-based \cite{Otarid2026} laboratory measurements and beam tests at the DESY II test-beam facility and at the high-rate MedAustron Medical Accelerator have established the functionality of the APA readout concept and fully-efficient detection of MIPs. Detailed performance characterisations are ongoing. 

A new version of the SPARC chiplet with minor improvements is foreseen to be submitted for production by early 2027.
Two Analog Pixel Test Structure (APTS) chiplets \cite{buckland2024} with a pixel pitch of 20~µm and variants of the \emph{NCross} n-layer design will be included in the same submission, to compare the performance of the new design with previous APTS chiplets of the same pitch. 

The OCEAN-65 joint OCTOPUS/MANTA chiplet currently under design compares
alternative front ends and AC- and DC-coupled collection electrodes in nine matrices of 4$\times$4 active pixels at 20$\times$20~µm$^2$ pitch and parallel readout.

The full-column OCTOPUS-1 beam-telescope demonstrator is foreseen to be submitted in a later DRD3 Multi-Project Run (MPR), following consolidated testing results from the various demonstrator chiplets.

\section{Conclusions and Outlook}

The TPSCo 65 nm process technology offers a promising basis for the OCTOPUS lepton-collider vertex-detector developments. Simultaneous fulfilment of spatial resolution, timing, power and rate requirements has however not yet been achieved with existing technology demonstrators and remains the principal system-level challenge. Simulation studies show that the performance targets can be reached with a pixel pitch of approximately 20$\times$20~µm$^2$, using an optimised sensor design and analog charge readout. An innovative asynchronous readout concept based on APA trees has been proposed and is currently being  validated in the SPARC demonstrator chip. Further technology demonstrators under design will provide successive steps towards assessing the integrated performance in the full-column OCTOPUS-1 beam-telescope demonstrator.

\acknowledgments
This work has been performed within the framework of the DRD3 Collaboration and the OCTOPUS Project.
Funding has been provided by the European Structural and Investment Funds and the Ministry of Education, Youth and Sports of the Czech Republic through projects LM2023040 CERN-CZ and FORTE (CZ.02.01.01/00/22\_008/0004632), as well as by the Deutsche Forschungsgemeinschaft (DFG, German Research Foundation) under Germany’s Excellence Strategy, Cluster of Excellence “Color meets Flavor” (EXC 3107, Project-ID 533766364).
J. Dilg and A. Ilg acknowledge support from the Swiss National Science Foundation (SNSF) under grant no. 223515.

\end{document}